# From intermittent to continuous: dispersion-accumulation-based microwave frequency measurement using a recirculating frequency-shifting loop

Chi Jiang[a,b,†], Taixia Shi[a,b,†], Hang Yang[a,b], Yiqing Liu[a,b], and Yang Chen[a,b,*]

[a] Shanghai Key Laboratory of Multidimensional Information Processing, East China Normal University, Shanghai 200241, China
[b] School of Information and Electronic Engineering, East China Normal University, Shanghai 200241, China
†These authors contributed equally.
*Correspondence to: ychen@ce.ecnu.edu.cn

## Abstract

Microwave photonic frequency measurement based on frequency-to-time mapping (FTTM) via dispersion can perform fast measurements within a broad bandwidth. However, its frequency resolution is restricted by the limited dispersion provided by the dispersive medium. To overcome this limitation, our previous work proposed accumulating dispersion in a switch-gated fiber loop, which significantly improves the frequency resolution; nevertheless, the signal at the target round-trip number is selected by time-domain gating, making the measurement intrinsically intermittent. In this work, we propose and experimentally demonstrate a dispersion-accumulation-based continuous microwave frequency measurement method using a recirculating frequency-shifting loop. By incorporating a frequency shifter inside the loop, different round trips are tagged at different optical frequencies, so that the signal at the target round-trip number is selected in the frequency domain, and continuous signal injection is maintained with a 100% optical-injection duty cycle, eliminating the dead time inherent to switch-gated schemes. A wavelength-dependent dispersion accumulation model is established to estimate the matched chirp rate for each target round-trip number. Up to 31 round trips are supported with an accumulated dispersion of 204,643 $ps^2$, and a frequency resolution of 45.4 MHz is achieved within an analysis bandwidth of 19.44 GHz. Besides, the measurement performance can be reconfigured by selecting a different target round-trip number, which requires only redesigning the electrical chirped signal and retuning the tunable optical filter, without modifying the optical hardware: as the target round-trip number increases from 1 to 31, the frequency resolution improves from 1.16 GHz to 45.4 MHz, the temporal resolution varies accordingly from 1 ns to 25 ns, and the analysis bandwidth is maintained around 20 GHz.

**Keywords:** Frequency measurement, microwave photonics, optical dispersion, spectrum sensing.

## 1. Introduction

Fast and accurate microwave frequency measurement over a broad analysis bandwidth provide essential spectral information for electronic systems operating in increasingly congested and dynamic electromagnetic environments. Such capabilities are particularly important in cognitive radio, where rapid identification of idle channels across a wide spectrum enables dynamic spectrum access and improves spectrum utilization [1–4]. Similar requirements arise in autonomous driving and vehicular networks, where radar sensing and wireless communication share crowded spectrum, and fast spectrum measurement helps allocate suitable frequency bands for both functions, thereby reducing mutual interference [5,6]. In electronic warfare, rapid detection and characterization of threat signals support cognitive decision-making and effective countermeasures [7]. Conventional electronic solutions provide high measurement accuracy and frequency resolution through digital signal processing [8], enabling closely spaced spectral components to be distinguished. Nevertheless, as the instantaneous bandwidth increases, achieving the high temporal resolution required for time-varying signals is increasingly constrained by the speed of electronic acquisition and real-time processing. Photonics-assisted microwave measurement can alleviate this limitation by exploiting the broad bandwidth and high-speed processing capabilities of photonic technologies [9–13].

Based on the physical variable to which the microwave frequency is mapped, photonics-assisted microwave frequency measurement methods can be categorized into frequency-to-power mapping (FTPM), frequency-to-space mapping (FTSM), and frequency-to-time mapping (FTTM). FTPM-based systems use an amplitude comparison function to convert the input frequency into an optical or electrical power ratio [14,15]. This implementation is simple and efficient for single-tone measurements, but simultaneous frequency components generally cannot be distinguished directly without scanning or other auxiliary techniques [16,17]. FTSM-based systems use photonic channelization to map different microwave frequency components to distinct spatial channels. Although this architecture supports broadband analysis, independent processing of these channels and subsequent signal synthesis increase the system complexity [18,19]. By contrast, FTTM-based systems map microwave frequencies to temporal pulse positions, establishing a direct correspondence between the input frequency and the output time delay. Different frequency components can therefore be resolved within the same time window according to their respective pulse positions, which is advantageous for multitone measurement. Moreover, by segmenting the recorded output waveform into consecutive measurement periods, retrieving the spectrum within each period, and arranging the resulting spectra along the time axis, a time–frequency representation of the input signal can be constructed. Based on the mechanism used to realize this FTTM, the two main implementations of FTTM are optical frequency-sweeping and filtering and dispersion-based pulse compression.

In FTTM based on optical frequency-sweeping and filtering, the signal under test (SUT) is first modulated onto a short-period chirped optical signal, so that each sweep period defines a time window for spectral analysis. The modulated optical signal is then either filtered directly in the optical domain or photodetected and subsequently filtered in the electrical domain. Within each sweep, the instantaneous frequency of a modulated chirped sideband is offset from that of the original chirped signal by the SUT frequency. The frequency-selective response of the fixed filter converts the swept sideband into a temporal pulse. Consequently, a change in the SUT frequency shifts the pulse position by an amount proportional to the frequency change, thereby establishing the FTTM [20–24]. Since each sweep period yields one spectral measurement, the period sets the temporal resolution, while the product of the chirp rate and period determines the frequency-sweeping range and thus limits the analysis bandwidth. Whereas the pulse position determines the measured frequency, the pulsewidth sets the frequency resolution. Obtaining the optimal frequency resolution requires the filter bandwidth to be matched to the chirp rate [25]. Under this matching condition, tens-of-MHz frequency resolution calls for chirp rates on the order of GHz/μs or below and comparable filter bandwidths. With such slow chirps, preserving a broad analysis bandwidth requires a longer sweep period, which degrades the temporal resolution; if a shorter sweep period is required, the frequency-sweeping range and hence the analysis bandwidth must instead be reduced. At chirp rates approaching GHz/ns, the matched filter bandwidth must increase to the GHz scale, limiting the optimal frequency resolution to the GHz level even though broader analysis bandwidths and nanosecond-scale temporal resolution can be achieved. Consequently, it is difficult for this approach to simultaneously provide broad analysis bandwidth, nanosecond-scale temporal resolution, and tens-of-MHz frequency resolution.

In dispersion-based FTTM, an optical signal with a quadratic temporal phase is first modulated by the SUT and then transmitted through a dispersive medium. When the dispersion is matched to the quadratic temporal phase, the modulated optical signal is compressed into narrow pulses. Different SUT frequencies result in different pulse delays, establishing a linear correspondence between the input microwave frequency and the compressed pulse position. The microwave spectrum can therefore be obtained from the temporal positions of the compressed pulses. Early implementations generated the required quadratic temporal phase by broadening mode-locked laser pulses in a dispersive medium before modulated by the SUT [26,27]. Each broadened pulse defined an individual measurement window. To prevent temporal aliasing, adjacent pulses had to remain nonoverlapping, leaving idle intervals between successive measurement windows. Consequently, SUT signal arriving within these intervals was excluded from the measurement. Short-pulse sampling was subsequently introduced to eliminate these idle intervals and achieve gap-free signal capture [28]. However, its analysis bandwidth was restricted to 4.86 GHz by the pulse repetition frequency. To extend gap-free analysis to broader frequency ranges, alternative approaches were developed to generate optical signals with quadratic temporal phases, including parabolic phase modulation, fractional Talbot designs, and direct modulation of chirped electrical signals onto optical carriers [29–32]. The parabolic-phase-modulation system in [29] used a linearly chirped fiber Bragg grating (LCFBG) with a group-delay dispersion (GDD) of 26 $ps^2$ and achieved a 448-GHz analysis bandwidth. However, its frequency resolution was limited to 16 GHz, and the resulting narrow pulses required a 500-GHz sampling oscilloscope (OSC) for capture, which prevented practical real-time analysis. A subsequent fractional-Talbot implementation increased the GDD of an LCFBG to 2600 $ps^2$ and improved the frequency resolution to 2.2 GHz over a 92-GHz analysis bandwidth [31]. Although the required OSC bandwidth was reduced to 28 GHz, a 92-GSa/s arbitrary waveform generator (AWG) was needed to generate the Talbot array illumination signal, resulting in demanding hardware requirements and increased system complexity. In [32], direct modulation of a V-shaped chirped electrical signal onto an optical carrier was combined with a dispersion-compensating fiber (DCF) with a GDD of 8657 $ps^2$, achieving a frequency resolution of 1.1 GHz over a 63.2-GHz analysis bandwidth. In the same system, duty-cycle enabling was used to extend the analysis bandwidth to 252.8 GHz, although this extended-bandwidth operation discarded part of the SUT. These results reveal a common limitation: although broad analysis bandwidths have been achieved, the frequency resolution remains at the GHz level and is constrained by the dispersion available from a single dispersive element. To overcome this limitation, fiber loops have been used to accumulate dispersion by passing the optical signal through the same dispersive medium over multiple round trips. In [33], a passive fiber loop achieved an equivalent GDD of 566,570 $ps^2$ and improved the frequency resolution to 30 MHz. However, the free spectral range (FSR) of the loop restricted the analysis bandwidth to 0.53 GHz. In our previous work [34], we proposed dynamic dispersion accumulation (DDA), in which optical switches gated a signal slice into a fiber loop and extracted it after a selected round-trip number. This approach avoided the FSR-imposed bandwidth restriction and achieved an accumulated GDD of 275,076 $ps^2$ with 128 round trips, corresponding to a frequency resolution of 27.9 MHz. However, to avoid crosstalk, each new slice could be injected only after the preceding slice had been extracted and the loop cleared, leaving the round-trip and clearing intervals as dead time that increased with the round-trip number. Switch-gated DDA therefore improves frequency resolution through dispersion accumulation but inherently yields intermittent measurements.

In this work, we propose and experimentally demonstrate a dispersion-accumulation-based microwave frequency measurement system using a recirculating frequency-shifting loop (RFSL), with the aim of eliminating the intermittent operation of switch-gated DDA while preserving the resolution enhancement provided by dispersion accumulation. The RFSL incorporates a frequency shifter (FS) that assigns a distinct optical carrier frequency to each round trip, allowing the signal at the target round-trip number to be extracted by an optical bandpass filter rather than temporal gating [35]. This enables continuous signal injection without loop clearing, yielding a 100% optical-injection duty cycle, because no portion of the SUT is discarded by either injection gating or loop clearing. Since the frequency shift also changes the optical wavelength and hence the GDD contributed by the DCF, we derive the total GDD by summing the wavelength-dependent contributions of successive round trips and use it to estimate the matched chirp rate for different target round-trip numbers. These theoretical estimates guide the chirp-parameter design, while system calibration corrects the residual FTTM mismatch for accurate frequency retrieval. The measurement performance can be reconfigured by redesigning the electrical chirped signal and retuning the optical filter, without modifying the optical hardware. Experiments using an RFSL containing three DCF modules show reasonable agreement between the experimentally matched chirp rates and the wavelength-dependent dispersion model. This configuration provides up to 31 observable round trips. At $N = 31$, the accumulated GDD reaches 204,643 $ps^2$, and a frequency resolution of 45.4 MHz is achieved within an analysis bandwidth of 19.44 GHz. By eliminating the dead time associated with switch-gated dispersion accumulation, this work advances high-resolution dispersion-based measurement from intermittent to continuous operation. This capability is particularly important for nonstationary and short-duration signals whose spectral changes would otherwise be missed during gated measurement intervals. To the best of our knowledge, this represents the first demonstration of a dispersion-based microwave photonic frequency measurement system that simultaneously achieves ultra-large dispersion accumulation, continuous measurement of the SUT, and a measurement bandwidth of several tens of GHz. The proposed dispersion-accumulation-based microwave frequency measurement using an RFSL therefore provides a promising basis for future applications in dynamic spectrum access, radar–communication interference monitoring, and electronic reconnaissance, where broadband and rapid spectral acquisition, continuous observation, and fine frequency discrimination are required simultaneously.

## 2. Principle

The core of the proposed dispersion-accumulation-based microwave frequency measurement using an RFSL is to achieve a high accumulated dispersion by having the SUT-modulated chirped optical signal recirculate in a fiber loop, while the measurement continuity is guaranteed by tagging each round trip in the frequency domain, as illustrated in Fig. 1(a). First, the SUT is loaded onto a periodic chirped optical signal at a Mach–Zehnder modulator (MZM) biased as a carrier-suppressed double-sideband (CS-DSB) modulator. The complex envelope of the periodic chirped optical signal can be expressed as

$$E_{\mathrm{chirp}}(t) \propto \exp\left(\mathrm{j}2\pi f_{\mathrm{a}}t + \mathrm{j}\pi kt^2\right), \tag{1}$$

where $f_{\mathrm{a}}$ and $k$ are the start frequency and the chirp rate of the chirped optical signal, respectively. After the CS-DSB modulation by a single-tone SUT with a frequency of $f_{\mathrm{x}}$, two first-order optical sidebands are generated, and the complex envelope of the modulated optical signal is

$$E_{\mathrm{MZM}}(t) \propto E_{\mathrm{chirp}}(t) \left[\exp\left(\mathrm{j}2\pi f_{\mathrm{x}}t\right) + \exp\left(-\mathrm{j}2\pi f_{\mathrm{x}}t\right)\right]. \tag{2}$$

According to the analysis in [36], when the chirp rate matches the dispersion experienced by the optical signal, i.e., $k = -1/\left(2\pi\ddot{\Phi}\right)$, the dispersion compresses the two sidebands into two symmetric pulses. Using the time difference $\Delta t$ between the two pulses, the frequency of the SUT is retrieved by

$$f_{\mathrm{x}} = \left|k\Delta t/2\right|. \tag{3}$$

Through this process, the frequency of the SUT is mapped to the temporal position of the compressed pulses, realizing the FTTM. The frequency resolution is determined by the compressed pulsewidth $\tau$, as $\delta f = |k\tau|$. Since $\tau \approx 0.886/B_{\text{chirp}}$, where $B_{\text{chirp}} = |kT|$ is the bandwidth of the chirped optical signal within one period $T$, the frequency resolution can be expressed as

$$\delta f \approx \frac{0.886}{T} = \left| \frac{0.886}{2\pi \ddot{\Phi} B_{chirp}} \right|. \tag{4}$$

Eq. (4) indicates that the frequency resolution improves with the increase of dispersion. In practice, the frequency resolution determines the minimum resolvable spacing between adjacent spectral components, and a high resolution is therefore essential for analyzing dense and complicated spectra, such as those encountered in electronic reconnaissance and spectrum monitoring. Moreover, since the frequency of the SUT is retrieved from the temporal positions of the compressed pulses, a fine resolution also benefits the measurement accuracy.

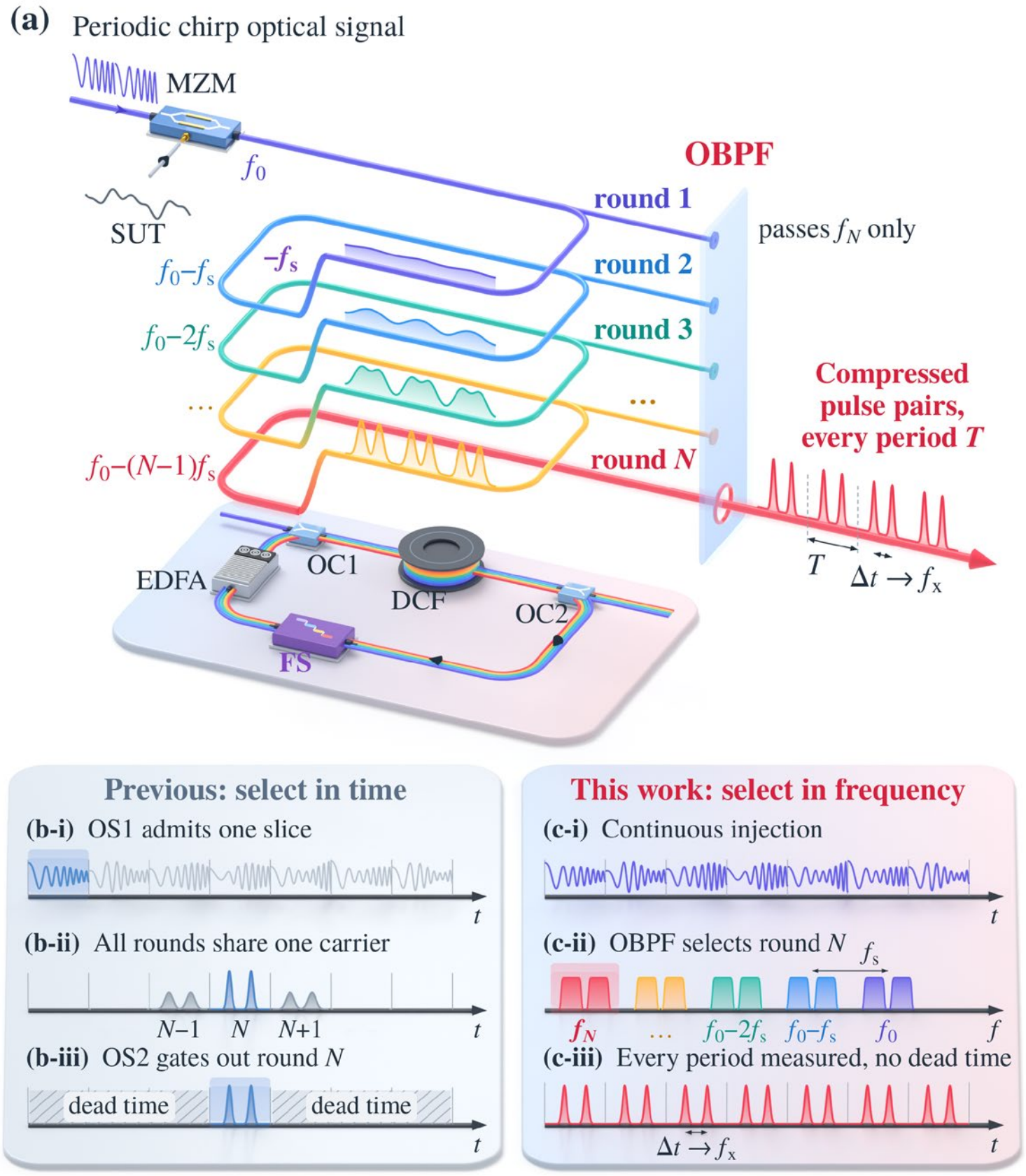

Fig. 1. (a) Schematic of the dispersion-accumulation-based microwave frequency measurement system using an RFSL. (b) Previous switch-gated scheme: (b-i) Waveform of the intermittent optical signal gated by OS1. (b-ii) and (b-iii) Waveform of the optical signal before and after OS2 is applied, respectively. (c) Proposed RFSL scheme: (c-i) Waveform of the continuously injected modulated optical signal. (c-ii) Spectrum of the optical signal output from the RFSL. (c-iii) Waveform of the optical signal after filtering. SUT, signal under test; MZM, Mach–Zehnder modulator; OC, optical coupler; DCF, dispersion-compensating fiber; EDFA, erbium-doped fiber amplifier; FS, frequency shifter; OBPF, optical bandpass filter; OS, optical switch.

Motivated by this, our early work proposed DDA in a switch-gated fiber loop [34]. As shown in Figs. 1(b-i)–1(b-iii), an optical switch (OS1) opens to inject the modulated optical signal into the loop and closes afterwards; the signal slice recirculates to accumulate dispersion, while a fraction of the circulating signal is tapped to the output every round trip, so that the signals of all the round trips appear successively and the desired one is identified by its arrival time; a second optical switch (OS2) is turned off after the predetermined round trips to terminate the circulation and clear the loop. The frequency resolution has been successfully improved to tens of megahertz with the accumulated dispersion. However, time-domain gating imposes a structural penalty. Since all the round trips share the same optical carrier, the signal slices injected at different times cannot be distinguished from each other, and any overlap between them would corrupt the measurement. Therefore, a new signal slice can be injected only after the previous one has completed the accumulation, been gated out by OS2, and the loop has been completely cleared. As a result, only the slice of the modulated optical signal within the narrow injection gate is injected into the loop, while the SUT content during the round-trip and clearing intervals is irretrievably lost. The measurement is therefore intermittent, and the penalty becomes more severe as more round trips are accumulated, since a longer round trip prolongs the dead interval between successive injections. In other words, the intermittency is not an implementation flaw but an intrinsic consequence of selecting the signal at the target round-trip number in the time domain.

To eliminate this intrinsic intermittency while preserving the resolution enhancement brought by dispersion accumulation, the time-domain gating is abandoned: the optical switches are removed, and an FS is incorporated inside the loop. As shown in Fig. 1(a), the modulated optical signal is injected into a fiber loop through an optical coupler (OC1) and recirculates. In each round trip, the optical signal propagates through a DCF, where it acquires a frequency-dependent phase shift, so that the dispersion accumulates round by round; an erbium-doped fiber amplifier (EDFA) compensates for the loop loss, enabling the optical signal to survive tens of round trips; and the FS shifts the optical carrier to a lower frequency by a fixed amount of $f_{\mathrm{s}}$, such that the signals of different round trips are tagged at different frequencies. At the output of the loop, a fraction of the circulating signal is extracted through another optical coupler (OC2), and a narrowband optical bandpass filter (OBPF) selects the signal at the target round-trip number.

The operation of the RFSL-based continuous measurement is illustrated in Figs. 1(c-i)–1(c-iii). Owing to the FS, the optical carrier of the $N$-th round trip is shifted to

$$f_N = f_0 - (N-1) f_{\mathrm{s}}, \tag{5}$$

where $f_0$ is the center frequency of the optical signal entering the loop. All the round trips thus coexist in the time domain but occupy distinct spectral positions, as shown in Fig. 1(c-ii). By aligning the OBPF to $f_N$, the signal of the $N$-th round trip is extracted, as shown in Fig. 1(c-iii), while the other round trips are rejected by the filter. Since neither injection gating nor loop clearing is required, the modulated optical signal is continuously injected into the loop, and the optical-injection duty cycle is 100%. It should be emphasized that the RFSL introduces a fixed latency of $N\tau_{\mathrm{delay}}$ between the signal injection and the readout of the $N$-th round trip, where $\tau_{\mathrm{delay}}$ is the round-trip time. However, latency is not dead time: because the modulated optical signal is injected continuously, no portion of the SUT is discarded, in stark contrast to the switch-gated schemes.

Besides enabling the frequency-domain selection, the frequency shift makes the dispersion accumulation in the RFSL essentially different from that in the switch-gated loop. In the switch-gated loop, all the round trips share the same optical carrier, and the accumulated dispersion is simply a linear superposition of the identical dispersion of each round trip [34]. In the RFSL, however, the optical carrier is shifted by $f_{\mathrm{s}}$ in every round trip, and the dispersion coefficient $\beta_2$ of the DCF is wavelength dependent, so the total dispersion experienced by the extracted signal cannot be regarded as a linear superposition, but should be summed round by round as

$$\ddot{\Phi}_{\text{total}} = \sum_{i=1}^{N} \beta_2\left(\lambda_i\right) L, \quad \lambda_i = \frac{c}{f_0 - (i-1) f_{\text{s}}}, \tag{6}$$

where $\beta_2(\lambda)L$ is the GDD of one round trip, with $\beta_2(\lambda) = -D\lambda^2/(2\pi c)$, $D$ is the dispersion parameter, $L$ is the fiber length of one round trip, and $c$ is the light speed in a vacuum. Accordingly, the chirp rate for optimal compression of the $N$-th round trip is exactly determined by the accumulated dispersion,

$$k_N = -\frac{1}{2\pi \ddot{\Phi}_{\text{total}}}, \tag{7}$$

and the frequency of the SUT is retrieved from the pulse positions according to Eq. (3) with $k = k_N$. Throughout this work, all the theoretical chirp rates and the required signal bandwidths are calculated with the wavelength-dependent model in Eqs. (6) and (7), where the dispersion parameter $D$ is treated as wavelength-independent over the limited wavelength span accessed in the experiments. Notably, even with a constant $D$, $\beta_2(\lambda)$ still varies with wavelength: since the optical carrier is shifted toward lower frequencies, the round trips with larger frequency shifts experience slightly larger dispersion, so the accumulated dispersion after $N$ round trips slightly exceeds $N$ times the single-round-trip dispersion at the initial wavelength. Accordingly, the matched chirp rate is slightly lower than the value estimated from such a linear superposition. This correction is included in the theoretical chirp rates calculated using Eqs. (6) and (7). Based on these theoretical calculations, Section 3.1 describes the experimental implementation and the selection of the chirp-signal parameters. At $N = 31$, the chirp setting yielding the best observed compressed-pulse shape provides an initial estimate of the accumulated GDD through Eq. (7). However, a visually optimized pulse shape only approximately identifies the matched compression condition; it does not guarantee that $k_N$ is sufficiently accurate as the FTTM slope used for quantitative frequency retrieval in Eq. (3). To address this limitation, Section 3.2 applies system calibration to correct the FTTM and determine an effective reference GDD at $N = 31$. Using this reference, Eqs. (6) and (7) then predict the matched chirp rates at other target round-trip numbers. Since these configurations involve different wavelength spans and the model remains an approximation to the actual dispersion accumulation, each FTTM is calibrated individually in Section 3.3 before quantitative evaluation.

As indicated by Eqs. (4) and (6), the frequency resolution improves with the increase of the round-trip number $N$, which is the essential benefit of the dispersion accumulation. Physically, for a fixed available signal bandwidth $B_{\text{chirp}}$, a larger accumulated dispersion corresponds to a smaller matched chirp rate, and thus allows the period $T$ to be extended in proportion to $\ddot{\Phi}_{\text{N}}$ while maintaining the optimal compression; the finer resolution is a direct consequence of the longer temporal aperture. The improvement is not unlimited: the amplified spontaneous emission noise (ASE) from the EDFA accumulates over the round trips, degrading the optical signal-to-noise ratio (SNR) of the extracted round trip, which sets the practical upper bound of $N$. Apart from $N$, the frequency shift is the other key design parameter of the RFSL: $f_{\text{s}}$ must exceed the signal bandwidth, i.e., $f_{\text{s}} > 2B_{\text{chirp}}$, to avoid the spectral overlap between adjacent round trips, which is the necessary condition for replacing time-domain gating with frequency-domain selection.

## 3. Experimental setup and results

### *3.1 Experimental setup*

The experimental setup of the RFSL-based continuous microwave frequency measurement system is shown in Fig. 2. A continuous-wave (CW) light wave from a laser diode (LD, ID Photonics, CoBriteDX1-1-C-H01-FA) centered at 193.365 THz (1550.4 nm) with an output power of 16 dBm is sent to a dual-parallel Mach–Zehnder modulator (DP-MZM, Fujitsu

FTM7961EX). A periodic chirped electrical signal with a period of 25 ns and a bandwidth of 19.5 GHz is generated by an AWG (Keysight M8195A) and applied to the DP-MZM through a 90° hybrid. Biased as a carrier-suppressed single-sideband (CS-SSB) modulator using a modulator bias controller (PlugTech MBC-IQ-03), the DP-MZM converts the CW light into the periodic chirped optical signal described in Section 2. The chirped optical signal then passes through a MZM (Fujitsu FTM7938EZ), which is biased as a CS-DSB modulator and driven by the SUT amplified by an electrical amplifier (EA, Multilink MTC5515), so that the SUT is loaded onto the chirped optical signal. An erbium-doped fiber amplifier (EDFA1, Amonics AEDFA-PKT-DWDM-15-B-FA) compensates for the insertion and conversion losses of the two modulators, and a dense wavelength-division multiplexer with a bandwidth of 100 GHz acts as the optical bandpass filter (OBPF1) to suppress the out-of-band ASE noise. The modulated optical signal is subsequently injected into the RFSL through an optical coupler (OC1).

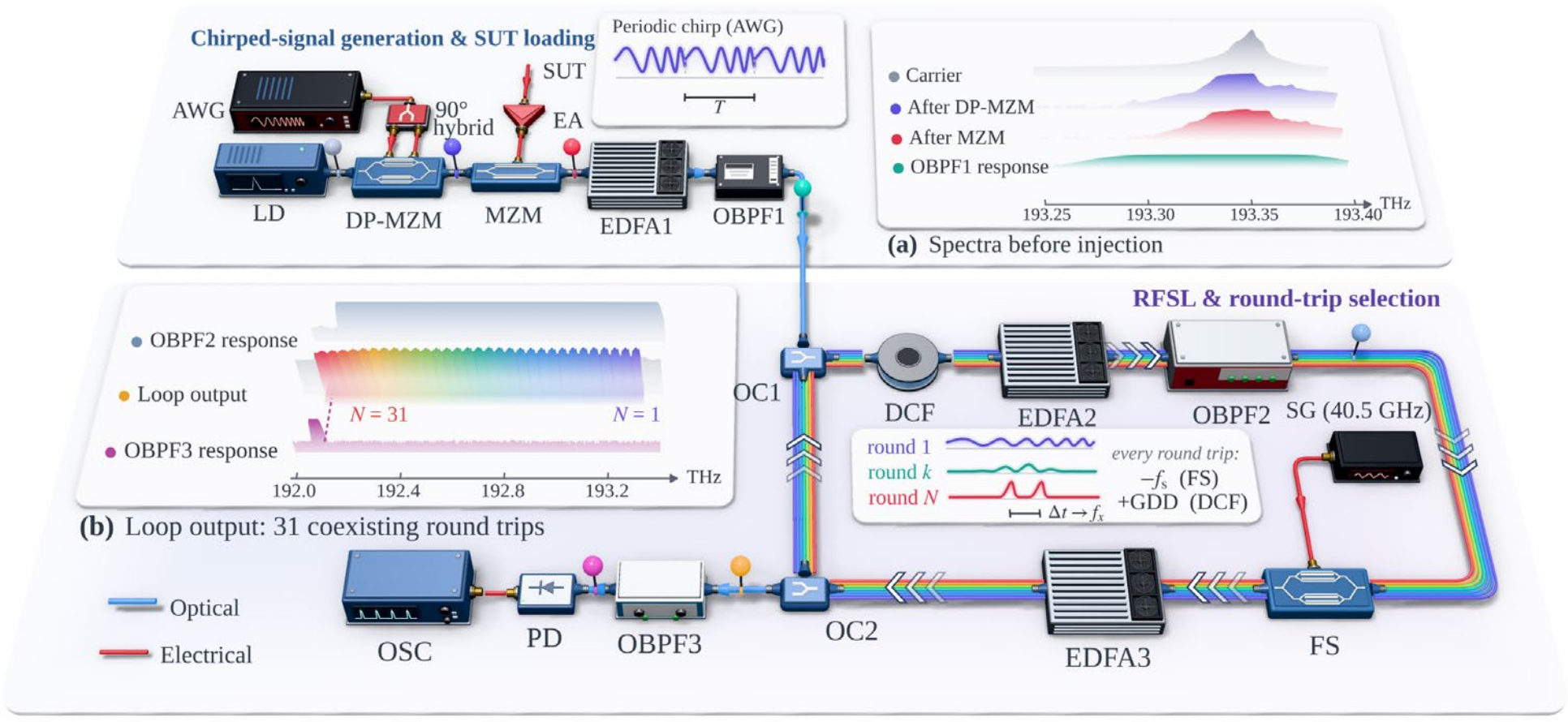

Fig. 2. Experimental setup of the RFSL-based continuous microwave frequency measurement system. (a) Measured optical spectra of the optical carrier, the signal after the DP-MZM, the signal after the MZM, and the transmission response of OBPF1. (b) Measured optical spectrum of the fiber-loop output, together with the transmission responses of OBPF2 and OBPF3. LD, laser diode; DP-MZM, dual-parallel Mach–Zehnder modulator; MZM, Mach–Zehnder modulator; AWG, arbitrary waveform generator; SG, signal generator; EA, electrical amplifier; SUT, signal under test; EDFA, erbium-doped fiber amplifier; OBPF, optical bandpass filter; OC, optical coupler; DCF, dispersion-compensating fiber; FS, frequency shifter; PD, photodetector; OSC, oscilloscope.

The RFSL consists of three cascaded DCF modules, two EDFAs (EDFA2 and EDFA3), an optical bandpass filter (OBPF2, Coherent Waveshaper 4000A), and an FS. The three DCF modules provide a GDD of 6540.7 $ps^2$ at the loop-input optical wavelength of 1550.4 nm, and the dispersion accumulates round by round as analyzed in Eq. (6). EDFA2 and EDFA3 jointly compensate the loop loss so that the optical signal can survive tens of round trips, while OBPF2 confines the in-loop noise bandwidth. The FS is implemented with a DP-MZM, driven by a 40.5-GHz microwave signal from a signal generator (SG, Ceyear 1434G), which shifts the optical signal to a lower frequency by $f_s = 40.5$ GHz in every round trip, so that different round trips are tagged at different optical frequencies. The value of $f_s = 40.5$ GHz is chosen to accommodate the full bandwidth of the modulated optical signal, since avoiding spectral overlap between adjacent round trips requires $f_s > 2B_{\text{chirp}}$, where the factor of two accounts for the CS-DSB modulation of the SUT. A fraction of the circulating signal is extracted through OC2, and a narrowband tunable optical bandpass filter (OBPF3, EXFO XTM-50) selects the desired $N$-th round trip, which is then detected by a photodetector (PD, u2t MPRV1331A) and recorded by an OSC (LeCroy WaveMaster 820Zi-B, 80 GSa/s).

Figure 2(a) shows the optical spectra along the signal path before injection into the RFSL, including the optical carrier, the chirped optical signal after the DP-MZM, the CS-DSB modulated signal after the MZM, and the passband response of OBPF1. After the DP-MZM, the spectrum is broadened toward the lower-frequency side, indicating the generation of the chirped optical sideband. After the MZM, two first-order sidebands carrying the SUT are generated; since the SUT frequency is 5 GHz, the two sidebands are separated by only 10 GHz, which is smaller than the bandwidth of the chirped optical signal, so that they overlap with each other in the optical spectrum. The passband of OBPF1 covers the modulated optical signal while rejecting the out-of-band noise.

Figure 2(b) shows the optical spectrum at the output of the fiber loop, together with the passband responses of OBPF2 and OBPF3. A series of comb-like spectral bands spaced by 40.5 GHz is observed, extending toward lower frequencies. Each spectral band corresponds to one round trip, which directly verifies that the round trips coexist in the time domain while occupying distinct spectral positions. In this measurement, up to 31 round trips are observed within the passband of OBPF2. It should be noted that, since OBPF2 is placed before the FS inside the loop, its transmission response is associated with the optical signal before frequency shifting, and is therefore offset by one frequency shift $f_s$ with respect to the loop-output spectrum. Its broadband flat-top passband covers all the round trips, whereas the narrowband OBPF3 is aligned to the desired spectral band to extract it from the others. The gradually rising noise floor toward lower frequencies reflects the ASE noise accumulated over the round trips and the associated degradation of the optical signal-to-noise ratio, which sets the practical upper bound of $N$ as discussed in Section 2.

As shown in Fig. 2(b), the system supports up to 31 round trips using the available devices in our laboratory. To verify the highest frequency resolution achievable with the proposed scheme, the 31st round trip is selected for extraction, since the frequency resolution improves with the round-trip number. The parameters of the chirped electrical signal are designed accordingly. At the 31st round trip, the LFM parameters are adjusted experimentally to obtain the best observed compressed-pulse shape, yielding an experimentally matched chirp rate of 0.78 GHz/ns. The pulse-compression matching condition then gives an initial effective accumulated GDD of 204,045 $ps^2$. Over these 31 round trips, the optical signal occupies successively shifted center wavelengths from 1551.4 nm to approximately 1561.6 nm. The chirp bandwidth is set to 19.5 GHz, close to but below the upper limit of $f_s/2 = 20.25$ GHz imposed by the condition $f_s > 2B_{\text{chirp}}$, so that the period $T = B_{\text{chirp}}/k$ takes the largest integer value (25 ns) allowed by this limit and, since the frequency resolution improves with the period according to Eq. (4), a nearly optimal frequency resolution is achieved. The resulting bandwidth and period are exactly the aforementioned parameters of the chirped electrical signal generated by the AWG. In principle, the analysis bandwidth could be extended beyond 19.5 GHz by increasing $B_{\text{chirp}}$ and accordingly $f_s$ to maintain spectral separation between adjacent round trips. More critically, an OSC bandwidth higher than the current 20 GHz would be required to capture the resulting narrower compressed pulses; otherwise, instrument-induced pulse broadening would prevent the experimental frequency resolution from approaching the theoretical value. For the measurements presented below, the chirp parameters are designed within the bandwidth constraints of the experimental system. The corresponding chirp rates and required signal bandwidths at other target round-trip numbers are calculated using Eqs. (6) and (7), with the result obtained at $N = 31$ serving as the reference.

### 3.2 Verification of dispersion accumulation and frequency measurement

First, the dispersion accumulation in the RFSL is verified by extracting the signals at different round-trip numbers while the parameters of the chirped signal are fixed at those matched to $N = 31$, i.e., a period of 25 ns and a bandwidth of 19.5 GHz. A 5-GHz single-tone signal is employed as the SUT. Figure 3(a) shows the simulated output waveforms at $N = 5$, 10, 15, 20, 25, 30, and 31. In the simulation, the accumulated dispersion at each round-trip number is summed round by round according to Eq. (6), and the intensity is normalized to the peak at $N = 31$. Since the accumulated dispersion at $N < 31$ is smaller than the matched value, the chirped optical signal cannot be sufficiently compressed: as $N$ decreases, the compressed pulse broadens, and its peak amplitude decreases, until no compressed pulse can be observed at $N = 5$. As $N$ approaches 31, the accumulated dispersion approaches the matched value, and the pulse becomes gradually narrower. The corresponding experimental results are shown in Fig. 3(b), where OBPF3 is tuned to extract the signals at the same round-trip numbers and the output waveforms are recorded by the OSC; the measured pulses evolve with the round-trip number in good agreement with the theoretical prediction. Accordingly, a fully compressed pulse is obtained only at the target round-trip number of $N = 31$, where the accumulated dispersion matches the chirp rate; at all other round-trip numbers, the accumulated dispersion is below the matched value, leaving the signal incompletely compressed and spread in time. Note that the waveforms at round-trip number below 31 appear larger, relative to the pulse at $N = 31$, in the experiment than in the simulation, because the useful-signal power decreases in the later round trip. This decrease is attributed to ASE accumulation, which reduces the effective EDFA gain available to the useful signal, making it insufficient to fully compensate the loop loss. Neither this power variation nor ASE noise is included in the simulation. Nevertheless, the accumulated noise does not significantly affect the measured waveform at $N = 31$, where the compressed pulse remains clearly distinguishable, with a measured pulsewidth of 53.1 ps, compared with 45.5 ps in simulation. These results confirm that the dispersion indeed accumulates round by round in the RFSL, consistent with Eq. (6), and that the signal at any target round-trip number can be selectively extracted in the frequency domain by tuning OBPF3, without time-domain gating or loop clearing, which is the physical basis of the continuous measurement.

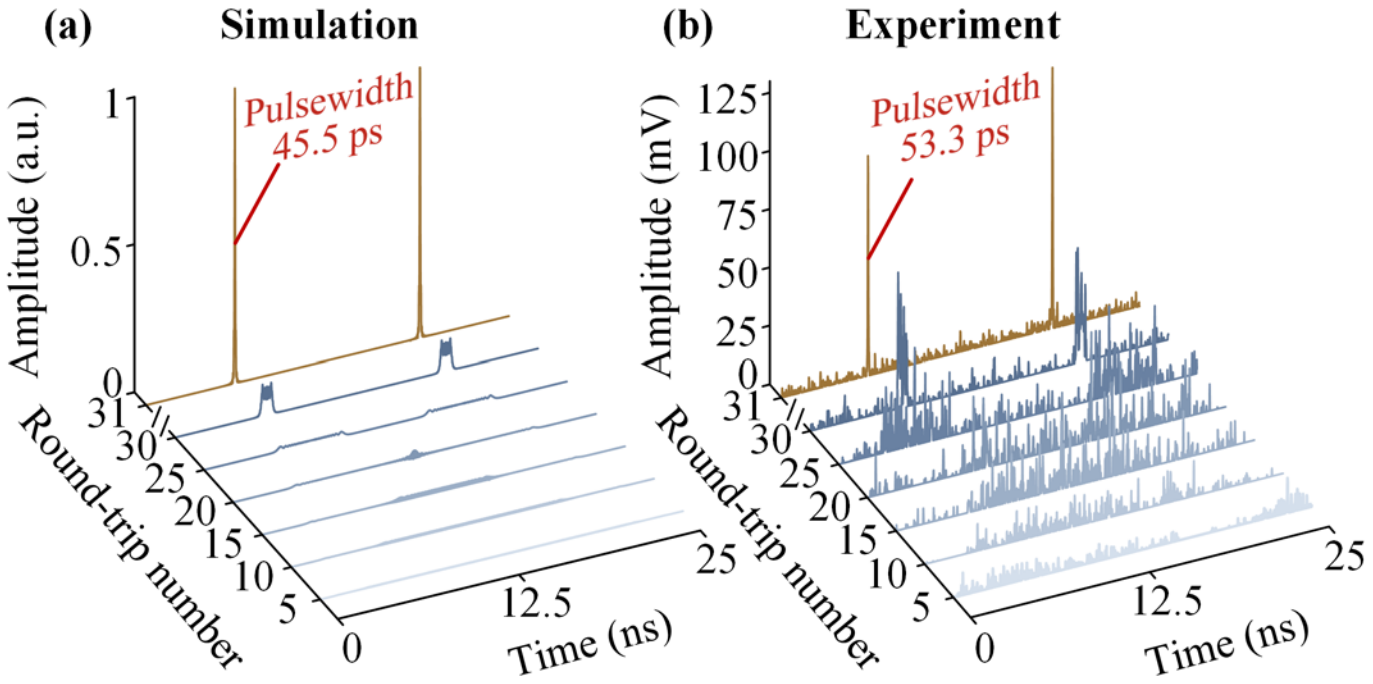

Fig. 3. (a) Simulated and (b) experimentally measured output waveforms at $N = 5$, 10, 15, 20, 25, 30, and 31, with the chirped signal fixed at the parameters matched to $N = 31$ and a 5-GHz single-tone signal as the SUT. The simulated intensities are normalized to the peak value at $N = 31$.

Then, the measurement performance at $N = 31$ is characterized. Since pulse-shape observation alone does not provide sufficient accuracy for quantitative FTTM, system calibration is applied to the initial mapping derived from the experimentally matched chirp setting. The calibration yields an effective accumulated GDD of 204,643 $ps^2$ and an analysis bandwidth of 19.44 GHz. The calibrated mapping is used for the frequency measurement in Fig. 4, and Fig. 4(d) also includes the pre-calibration errors for comparison. Figure 4(a) shows typical compressed pulses within one period when a 1-GHz single-tone signal is employed as the SUT. The two pulses are symmetric about the center of the period. To accurately determine their time difference from the discretely sampled OSC waveforms, the position of each pulse is refined using three-point parabolic interpolation [37]. Specifically, a parabola is fitted to the maximum sampled point of each pulse and its two immediately adjacent samples, and the vertex of the fitted parabola is taken as the refined pulse position. Then, the frequency of the SUT is retrieved from their time difference according to Eq. (3). The compressed pulsewidth is 52.1 ps, corresponding to a frequency resolution of 40.5 MHz, which is close to the theoretical value of 35 MHz predicted by Eq. (4). To evaluate the stability of the pulse compression, the pulsewidths of the compressed pulses over 350 successive periods are plotted in Fig. 4(b). The mean pulsewidth is 58.4 ps, corresponding to an average estimated frequency resolution of 45.4 MHz, with most values falling within the bounds of 58.4 ± 6.25 ps. This fluctuation arises primarily from the 12.5-ps sampling interval of the OSC (80 GSa/s), which limits the precision of capturing narrow pulse waveforms. Nevertheless, the pulsewidth fluctuation is sufficiently small and does not introduce a noticeable influence on the frequency resolution.

Figure 4(c) shows the compressed pulses when single-tone signals at 1, 3, 5, 7, and 9 GHz are employed as the SUT. The pulse positions move linearly with the SUT frequency, verifying the FTTM described in Section 2. The measurable one-sided frequency range is from 0 to $B_{\text{chirp}}/2 = 9.72$ GHz, because the time difference between the two pulses, $2f_x/k$, must be smaller than one period. This limitation arises from the CS-DSB modulation of the SUT, in which two symmetric pulses are generated within each period, and each input frequency is mapped to a pair of mirror components in the time–frequency representation. Throughout this work, the quoted analysis span follows the convention adopted in our previous DDA work and denotes the signed span extending symmetrically from minus half to plus half the chirp bandwidth, which is covered by these mirror components; for this calibrated analysis bandwidth, the signed span is 19.44 GHz, while the corresponding one-sided RF input range is 0–9.72 GHz. With CS-SSB modulation of the SUT, the one-sided range could be extended to the full chirp bandwidth. Figure 4(d) shows the frequency measurement errors before and after calibration. The first 100 measurements at each of the five frequencies are jointly used to determine a single proportional correction factor for the FTTM. The correction factor is then applied to all five frequencies, and the remaining 150 measurements at each frequency are used for evaluation. Before calibration, the median errors at 1, 3, 5, 7, and 9 GHz are +3.34, +9.11, +15.20, +20.43, and +26.41 MHz, respectively. After calibration, the corresponding median errors are +0.41, +0.32, +0.55, −0.08, and +0.04 MHz. The absolute median error does not exceed 0.55 MHz at any frequency, while the interquartile ranges (IQRS), defined as the intervals between the 25th and 75th percentiles, range from 1.56 to 2.16 MHz. Additionally, the mean frequency errors after calibration at 1, 3, 5, 7, and 9 GHz are +0.49, +0.37, +0.51, −0.02, and +0.01 MHz, respectively, with standard deviations of 1.29, 1.20, 1.43, 1.44, and 1.46 MHz. The approximately proportional raw errors indicate a systematic mismatch of 0.293% between the applied chirp rate and the initial FTTM slope.

Besides single-tone signals, the proposed system can also analyze time-varying signals. Figures 4(e) and 4(f) show the time–frequency analysis results of a chirped signal and a nonlinear frequency-modulated (NLFM) signal, respectively, both ranging from 2 to 7 GHz with a temporal length of 4 μs. The time–frequency characteristics of both signals are well recovered, demonstrating the capability of the proposed system for analyzing complicated microwave signals.

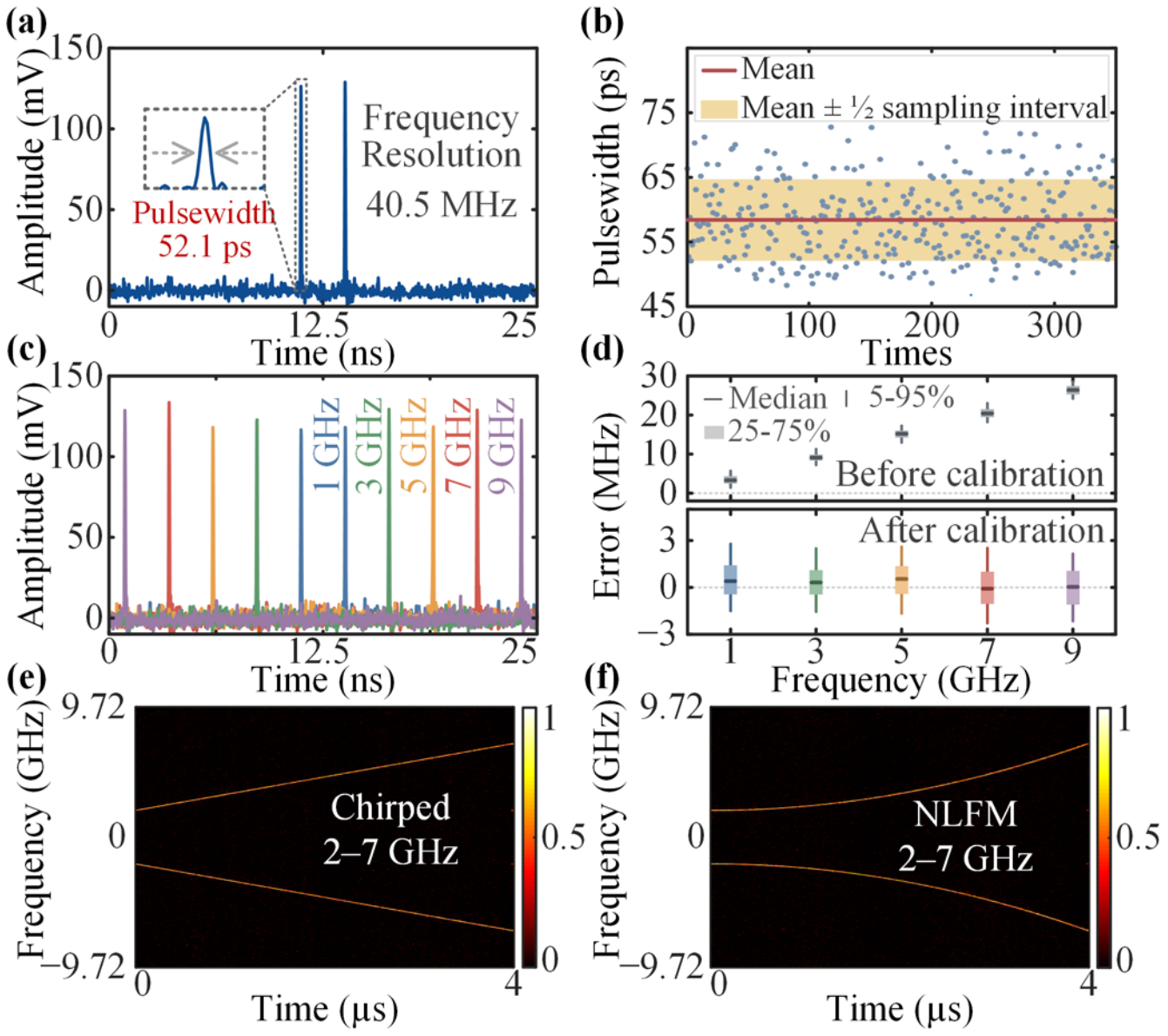

Fig. 4. (a) Typical compressed pulses within one period for a 1-GHz single-tone SUT. (b) Pulsewidths of the compressed pulses over 350 successive periods. (c) Compressed pulses for single-tone SUTs at 1, 3, 5, 7, and 9 GHz. (d) Frequency measurement errors over 150 repeated measurements for the five frequencies before and after mapping calibration. (e), (f) Time–frequency analysis results of a chirped signal and an NLFM signal ranging from 2 to 7 GHz, respectively.

### *3.3 Reconfigurable measurement performance through dispersion accumulation*

The results in Section 3.2 demonstrate the finest frequency resolution achieved at $N = 31$. In practice, however, the preferred measurement configuration depends on the signal to be analyzed: densely spaced spectral components call for a fine frequency resolution, whereas short-duration burst signals require a fine temporal resolution. In the proposed system, these two metrics are coupled through the chirp period $T$: under matched compression, Eq. (4) gives $\delta f \approx 0.886/T$, while $T$ also sets the temporal grid on which a time-varying SUT is analyzed, so a longer $T$ improves the frequency resolution but coarsens the temporal resolution. Since $T$ is determined by the target round-trip number $N$ through the matched chirp rate, dispersion accumulation provides a means to reconfigure the measurement performance according to the signal to be analyzed, rather than simply maximizing the frequency resolution. For the signals at different target round-trip numbers, the matched chirp rates are determined by Eqs. (6) and (7), and the periods are then chosen as $T = B_{\mathrm{chirp}}/k_N$ with $B_{\mathrm{chirp}}$ kept on the order of 20 GHz. In this way, optimal compression can be positioned at the target round-trip number without modifying the optical hardware.

To verify this reconfigurability, a 5-GHz single-tone signal is employed as the SUT, and the target round-trip number is set to $N = 1$, 5, 10, 15, 20, and 25, respectively. According to Eqs. (6) and (7), increasing $N$ increases the accumulated dispersion and therefore reduces the matched chirp rate. Since $B_{\mathrm{chirp}} = kT$, the reduced chirp rate enables the period to be extended while preserving a broad chirp bandwidth, thereby lengthening the temporal aperture and improving the frequency resolution according to Eq. (4). Using the effective reference GDD obtained from the calibration at $N = 31$, the theoretical chirp rates calculated using Eqs. (6) and (7) are 24.26, 4.85, 2.42, 1.61, 1.21, and 0.97 GHz/ns for the six configurations, with the corresponding periods being 1, 4, 8, 12, 16, and 20 ns. The chirp bandwidths for these configurations are 24.26, 19.39, 19.37, 19.35, 19.33, and 19.31 GHz, respectively. However, since the dispersion model remains approximate and the wavelength span varies with the target round-trip number, the FTTM at each target round-trip number is further calibrated. The resulting calibrated analysis bandwidths are 24.35, 19.60, 19.59, 19.51, 19.44, and 19.36 GHz, respectively. All subsequent frequency retrieval and resolution evaluation use these calibrated bandwidths. It should be noted that the chirp bandwidth at $N = 1$ exceeds half the frequency shift, so the spectral-overlap-free condition given in Section 2 would be violated if the SUT covered the full measurable range. The frequency shift is nevertheless kept unchanged at 40.5 GHz, because changing it would alter the wavelength step between successive round trips and thus introduce additional wavelength-dependent effects into the results. Instead, the SUT frequency is restricted to a small value, so that the modulated optical signal remains well within the passband of OBPF3 and spectrally separated from the adjacent round trips, ensuring crosstalk-free extraction of the target round trip. Figures 5(a) and 5(b) show that narrow compressed pulses are obtained at all six target round trips, with pulsewidths on the order of 50 ps. In Fig. 5(a), the horizontal axis represents the frequency retrieved from the pulse position according to the FTTM relation. As $N$ increases from 1 to 25, the experimental frequency resolution improves from approximately 1.16 GHz to 49.1 MHz. The deviation from theory is relatively large at $N = 1$ (1.16 GHz versus 886 MHz), because the ideal compressed pulse is shorter than the minimum pulsewidth that the 20-GHz OSC can resolve; the measured pulse is therefore broadened by the instrument response, and the broader bandwidth at $N = 1$ does not translate into a proportionally finer resolution. For the signal at other round-trip numbers, the ideal pulsewidths are already wider than this instrument-limited value, and the measured resolutions agree well with the theoretical values, e.g., 49.1 MHz versus 44.3 MHz at $N = 25$. Figure 5(c) shows the frequency measurement errors for the 150 measurements. The median frequency errors at $N = 1$, 5, 10, 15, 20, and 25 are +8.44, −1.36, −0.22, −0.81, −0.82, and −0.15 MHz, respectively. The corresponding IQR are 75.01, 11.21, 6.21, 5.57, 5.23, and 2.52 MHz, respectively. Additionally, the mean frequency errors at $N = 1$, 5, 10, 15, 20, and 25 are +7.17, −0.76, +0.37, −0.33, −0.39, and −0.04 MHz, respectively, with standard deviations of 52.56, 8.40, 4.90, 3.61, 3.86, and 2.00 MHz. Thus, as the target round-trip number increases, the progressively narrower error distributions indicate improved measurement repeatability. These results confirm that the optimal compression condition can be reconfigured to a target round-trip number through electrical chirped signal design, without modifying the optical hardware.

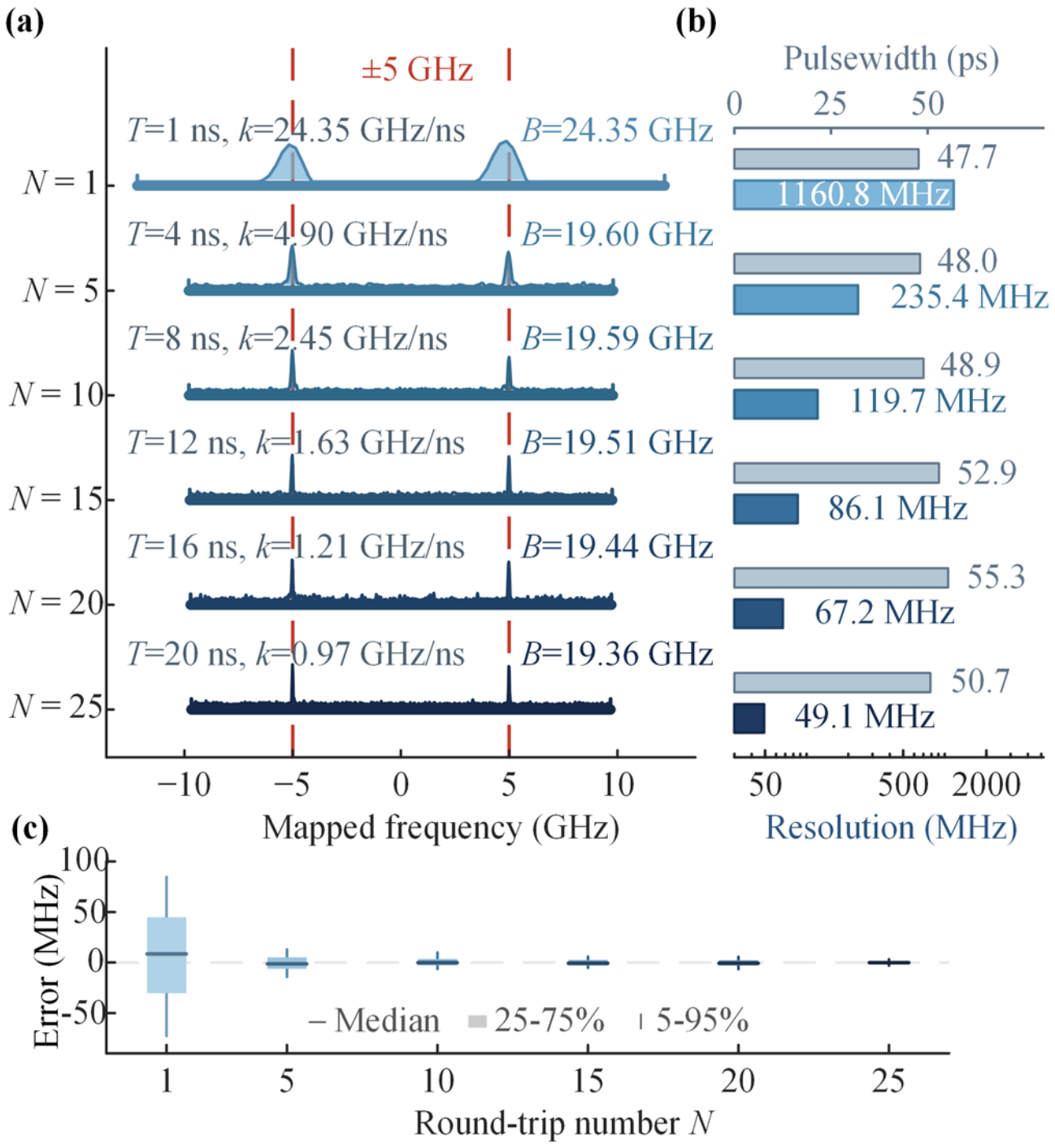

Fig. 5. (a) Retrieved spectra of a 5-GHz single-tone SUT at the target round-trip numbers of $N = 1$, 5, 10, 15, 20, and 25, with the chirped signal redesigned for each $N$. (b) Measured pulsewidths (gray) and the corresponding frequency resolutions (blue) at each $N$. (c) Frequency measurement errors over 150 repeated measurements at each $N$.

The improvement in frequency resolution enabled by reconfiguration is further verified using two-tone signals with different frequency separations, as shown in Fig. 6. For each configuration, 200 consecutive measurement periods are recorded. Figure 6(a) presents the retrieved spectra at $N = 5$, 10, 15, 20, and 25 for frequency separations of 50, 80, 100, 200, and 300 MHz. As the target round-trip number increases, progressively closer tones become distinguishable: at $N = 5$, only the pair separated by 300 MHz is resolved, whereas at $N = 25$, the pair separated by 50 MHz remains distinguishable. The resolving behavior over all the tested combinations is summarized in Fig. 6(b), where the boundary between the resolved and unresolved cases closely follows the theoretical frequency resolution given by Eq. (4). Figure 6(c) shows the errors of the measured frequency separations relative to the set values for all resolved configurations. For a given set separation, the error distributions generally become narrower as $N$ increases, indicating improved repeatability. For example, at a set separation of 300 MHz, increasing $N$ from 5 to 25 reduces the magnitude of the median error from 45.25 to 2.16 MHz and narrows the IQR from 86.11 to 7.94 MHz. It should be noted that the two peaks are resolved in all 200 measurements when the frequency separation is sufficiently larger than the frequency resolution. Near the frequency resolution limit, however, pulse merging can prevent the two peaks from being resolved in some periods, so not all 200 measurements are valid. The numbers of resolved measurements are 140/200 at $N = 5$ and separation of 300 MHz, 199/200 at $N = 10$ and separation of 200 MHz, 146/200 at $N = 15$ and separation of 100 MHz, 151/200 at $N = 20$ and separation of 80 MHz, and 189/200 at $N = 25$ and separation of 50 MHz. To further illustrate the period-to-period behavior underlying these distributions, Fig. 6(d) shows the measured frequency separations over 200 consecutive periods for three representative cases. At $N = 15$, the two-tone signal with separations of 200 and 100 MHz are measured as $198 \pm 28$ and $111 \pm 19$ MHz (mean ± standard deviation), respectively. All 200 measurements are resolved for the 200-MHz separation, whereas 146 of the 200 measurements are resolved for the 100-MHz separation; the remaining 54 unresolved measurements are marked by crosses on the set-separation line. At $N = 25$, the two-tone signal with a separation of 80 MHz is resolved in all 200 measurements and measured as $81 \pm 10$ MHz. These results demonstrate that increasing the round-trip number enables more closely spaced tones to be distinguished and their separation to be retrieved consistently. Together with Figs. 6(a)–6(c), these results show that increasing the target round-trip number improves the frequency resolution and, accordingly, the stability and reliability with which closely spaced spectral components are distinguished and measured.

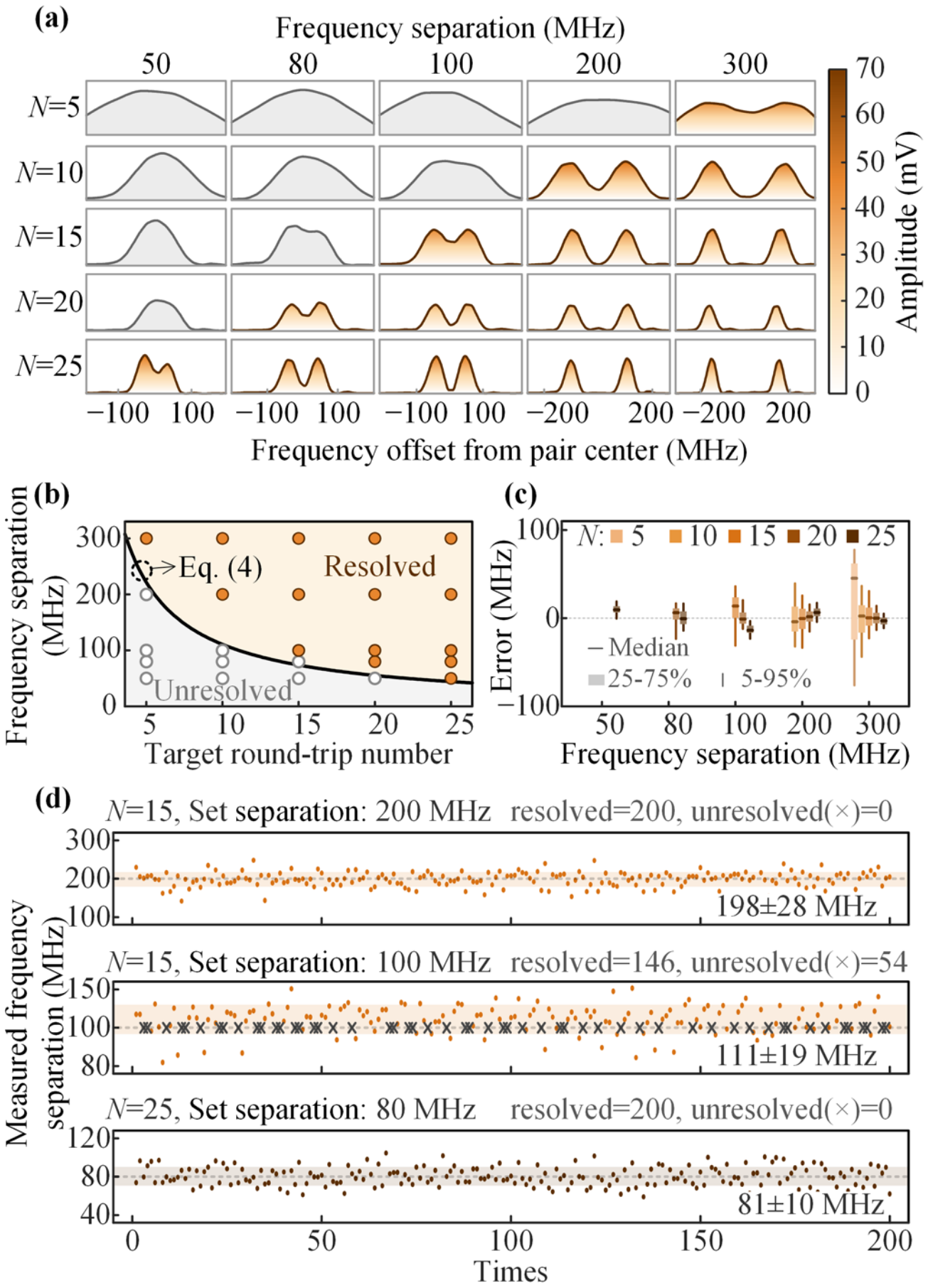

Fig. 6. (a) Retrieved spectra of two-tone signals at $N$ = 5, 10, 15, 20, and 25 (rows) with frequency separations of 50, 80, 100, 200, and 300 MHz (columns), each averaged over 200 consecutive measurement periods. (b) Resolved (filled circles) and unresolved (open circles) cases in the plane of frequency separation versus target round-trip number; the solid curve marks the theoretical frequency resolution given by Eq. (4). (c) Errors of the measured frequency separations relative to the set values. (d) Measured frequency separations over 200 measurement periods for three representative cases.

Reconfiguring the target round-trip number also changes the temporal resolution. Specifically, a larger $N$ requires a smaller matched chirp rate and a correspondingly longer chirp period. Since each period yields one measured spectrum, the longer period coarsens the temporal resolution. This consequence is examined in Fig. 7. A 7-GHz burst is superimposed on a continuous 5-GHz single-tone signal to compare the capture of short-duration signals at different $N$. For $N$ = 5, 15, and 25, the period is 4, 12, and 20 ns, respectively, and the burst duration is set equal to the corresponding period. As shown in Figs. 7(a), 7(c), and 7(e), the burst is localized within one measurement period and successfully identified in every case. In practical scenarios, however, the burst duration is arbitrary and generally not aligned with the measurement periods, so a burst may straddle two or more periods. To characterize the duration readout in such cases, we swept the burst duration for each configuration up to two chirp periods, with each acquisition contributing a single duration reading. The results are summarized in Figs. 7(b), 7(d), and 7(f), and show that the duration readout increases in steps of one chirp period as the set burst duration increases. On the one hand, a burst much shorter than one period deposits too little energy within any single period to form a detectable pulse, so bursts shorter than about half a period are occasionally missed. On the other hand, a captured burst is registered in every period it straddles: it reads one period when falling entirely within a single period and two periods when straddling a period boundary, so the same set duration can yield either of the two adjacent integer multiples (e.g., a $0.7T$ burst reads $T$ or $2T$). The duration readout is thus quantized with a step of one chirp period, and the minimum detectable burst duration is about half a period. These results quantify the temporal-resolution consequence examined in this figure: the resolution, set by the chirp period, coarsens from 4 ns at $N = 5$ to 20 ns at $N = 25$, forming a trade-off with the finer frequency resolution. Importantly, this trade-off does not reintroduce the intermittency of switch-gated schemes. Successive chirp periods are injected back-to-back with no injection or clearing interval, so the optical-injection duty cycle remains 100%. Only the temporal grid becomes coarser, while the fixed round-trip latency delays the readout but does not interrupt the measurement continuity.

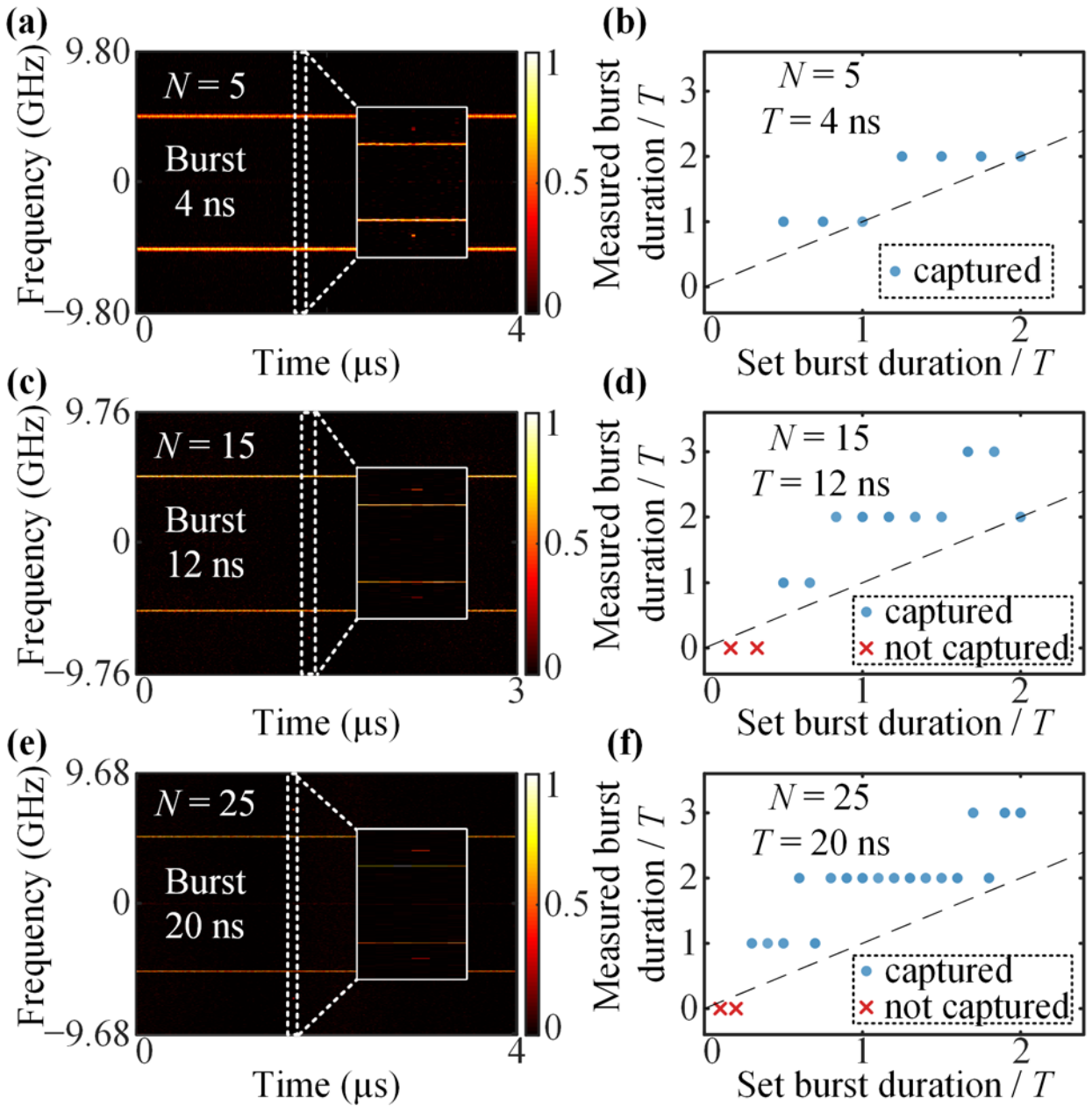

Fig. 7. Time–frequency analysis results for a continuous 5-GHz single-tone signal with a superimposed 7-GHz burst at (a) $N = 5$, (c) $N = 15$, and (e) $N = 25$, with the burst duration set equal to the chirp period, respectively. (b), (d), (f) Measured versus set burst duration, both normalized to the chirp period $T$ (dashed line: $y = x$).

Finally, the power dynamic range of the proposed system is investigated, as shown in Fig. 8. A 3-GHz single-tone signal is employed as the SUT, and the measurements are performed at $N = 5$, 10, 15, 20, and 25. Figure 8(a) presents the measured compressed-pulse waveforms at the five round-trip numbers, respectively, each containing the traces recorded at SUT powers of −22, −20, −14, −8, and −2 dBm. For clarity, each trace contains only one of the two symmetric compressed pulses. In each configuration, as the SUT power decreases from −2 to −22 dBm, the pulse amplitude decreases, and the pulse becomes less distinct from the noise, whereas the retrieved frequency remains approximately 3 GHz. Figure 8(b) summarizes the peak amplitudes of the compressed pulses versus the round-trip number at the five input powers. At each power level, the peak amplitude remains essentially unchanged as $N$ increases from 5 to 25, indicating that reconfiguring the target round-trip number does not change the power dynamic range; at each round-trip number, the amplitude decreases monotonically as the input power decreases from −2 to −22 dBm. At −22 and −20 dBm, the compressed pulses remain distinguishable from the noise, while the reduced SNR can increase period-to-period fluctuations in the extracted pulse positions. The highest SUT power was set to −2 dBm, above which the compressed-pulse amplitude would approach saturation. Accordingly, for every tested round-trip number, the compressed pulse remains detectable over the tested input-power range from −22 to −2 dBm, demonstrating a power dynamic range at least 20 dB under the tested conditions. In other words, within the tested range of $N$ = 5–25, reconfiguring the target round-trip number does not sacrifice the power dynamic range. Figure 8(c) shows the frequency-error distributions at five SUT power levels from −14 to −2 dBm, where pulse positions can be extracted consistently. Each box summarizes 45 measurements. Increasing $N$ markedly narrows the error distributions: the maximum IQRs at $N$ = 5, 10, 15, 20, and 25 are 17.89, 13.51, 7.74, 4.15, and 3.10 MHz, respectively, and the maximum absolute median errors across the five powers are 4.69, 4.24, 0.82, 0.87, and 0.56 MHz, respectively. The power dependence is most evident at $N$ = 5 and 10: as the SUT power increases from −14 to −2 dBm, their IQRs decrease from 17.89 to 4.95 MHz and from 13.51 to 7.10 MHz, corresponding to reductions of approximately 72% and 47%, respectively. At $N$ = 15, 20, and 25, the IQRs remain within 2.26–7.74 MHz across all five powers. Taken together, these results demonstrate that increasing $N$ improves the accuracy and repeatability of frequency retrieval while reducing its sensitivity to variations in SUT power. The narrower distributions at higher SUT powers reflect reduced noise-induced fluctuations, while the smaller median errors at larger $N$ reflect the associated improvement in frequency resolution.

The results in Figs. 5–8 demonstrate that the measurement performance of the RFSL can be reconfigured through electrical waveform design alone, without modifying the optical hardware. Increasing the selected $N$ reduces the matched chirp rate and extends the chirp period, thereby improving the frequency resolution but coarsening the temporal resolution. At $N$ = 25, the experimental frequency resolution reaches 49.1 MHz, close to the theoretical value of 44.3 MHz. Meanwhile, the one-period burst duration used in the temporal test increases from 4 ns at $N$ = 5 to 25 ns at $N$ = 31, illustrating the accompanying temporal trade-off. Nevertheless, successive chirp periods are injected back-to-back without interruption, preserving a 100% optical-injection duty cycle. In addition, a power dynamic range of at least 20 dB is demonstrated through compressed-pulse detection, with no noticeable change observed over the tested range of $N$ = 5–25; over the quantitatively evaluated range from −14 to −2 dBm, the maximum absolute median frequency error and maximum IQR are 4.69 and 18.44 MHz, respectively. The operating configuration can therefore be selected according to the application: a small $N$ favors the capture of short-duration microwave bursts, whereas a large $N$ favors the discrimination of closely spaced spectral components.

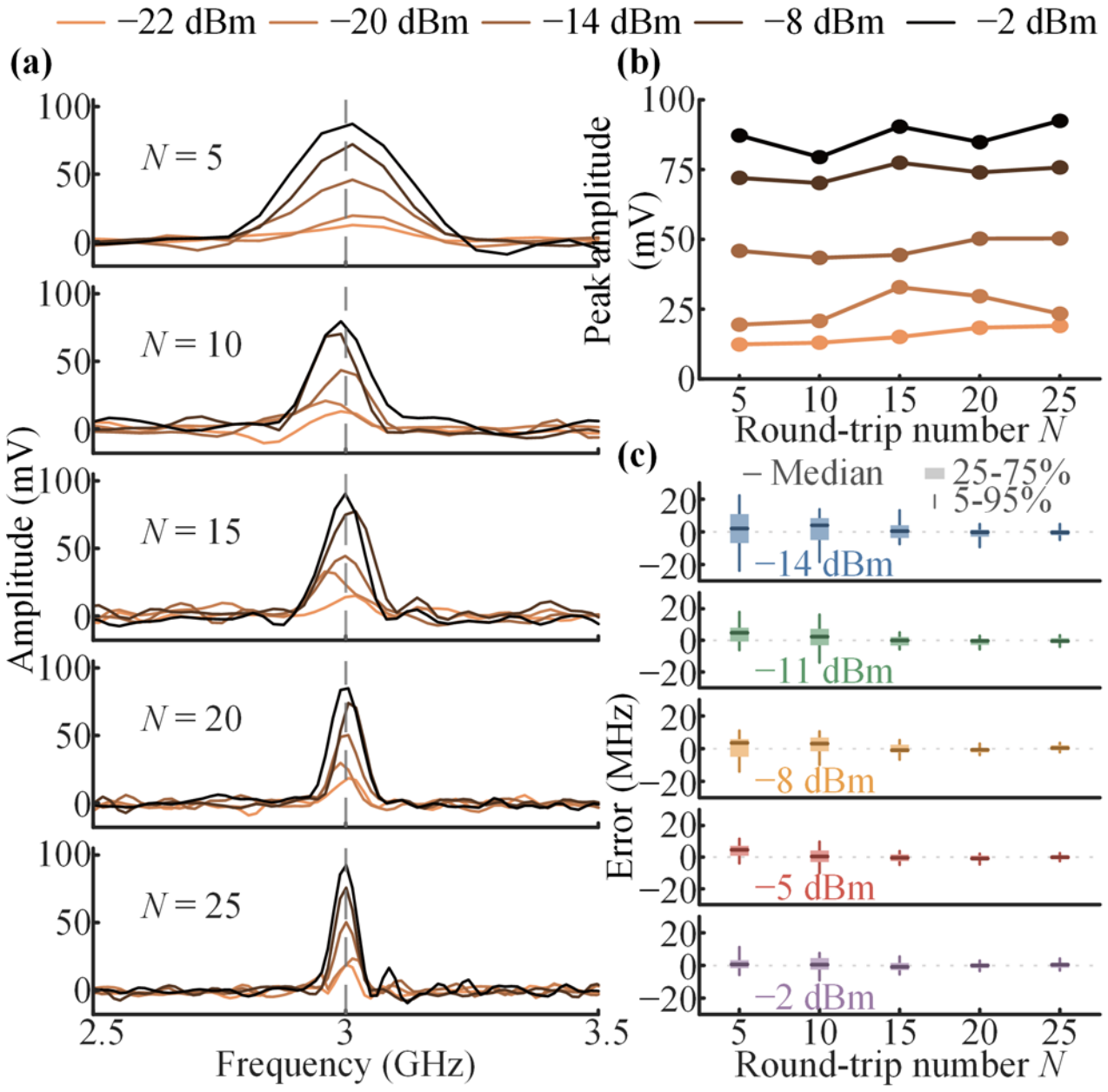

Fig. 8. (a) Compressed pulses for a 3-GHz single-tone SUT measured at $N = 5$, 10, 15, 20, and 25, respectively, each containing the waveforms recorded at input powers of −22, −20, −14, −8, and −2 dBm. (b) Peak amplitudes of the compressed pulses versus the round-trip number at the five input powers. (c) Measurement errors of the SUT frequency versus the round-trip number for input powers from −14 to −2 dBm.

## 4. Discussion

### *4.1 Equivalent dispersion and measurement performance*

For a given accumulated GDD, the RFSL permits different combinations of DCF module count and target round-trip number. However, such dispersion equivalence does not necessarily imply equivalent measurement performance, because these configurations differ in the round-trip number and the associated noise accumulation. For example, one DCF module extracted at $N = 15$ and three DCF modules extracted at $N = 5$ both correspond to 15 DCF-module passes. Figure 9 compares these two configurations under comparable chirp conditions. The chirp period is fixed at 4 ns, and the calibrated analysis bandwidths are 19.66 and 19.60 GHz, respectively. The slight bandwidth difference accounts for the small difference in accumulated GDD between the two configurations, because the individual DCF modules do not have exactly identical dispersion values and the wavelength-dependent dispersion is accumulated at 15 successively shifted wavelengths in the one-module configuration but only five in the three-module configuration. As the bandwidth difference is only 0.06 GHz, approximately 0.3% of the analysis bandwidth, it does not materially affect the validation of dispersion equivalence or the conclusions drawn from the comparison.

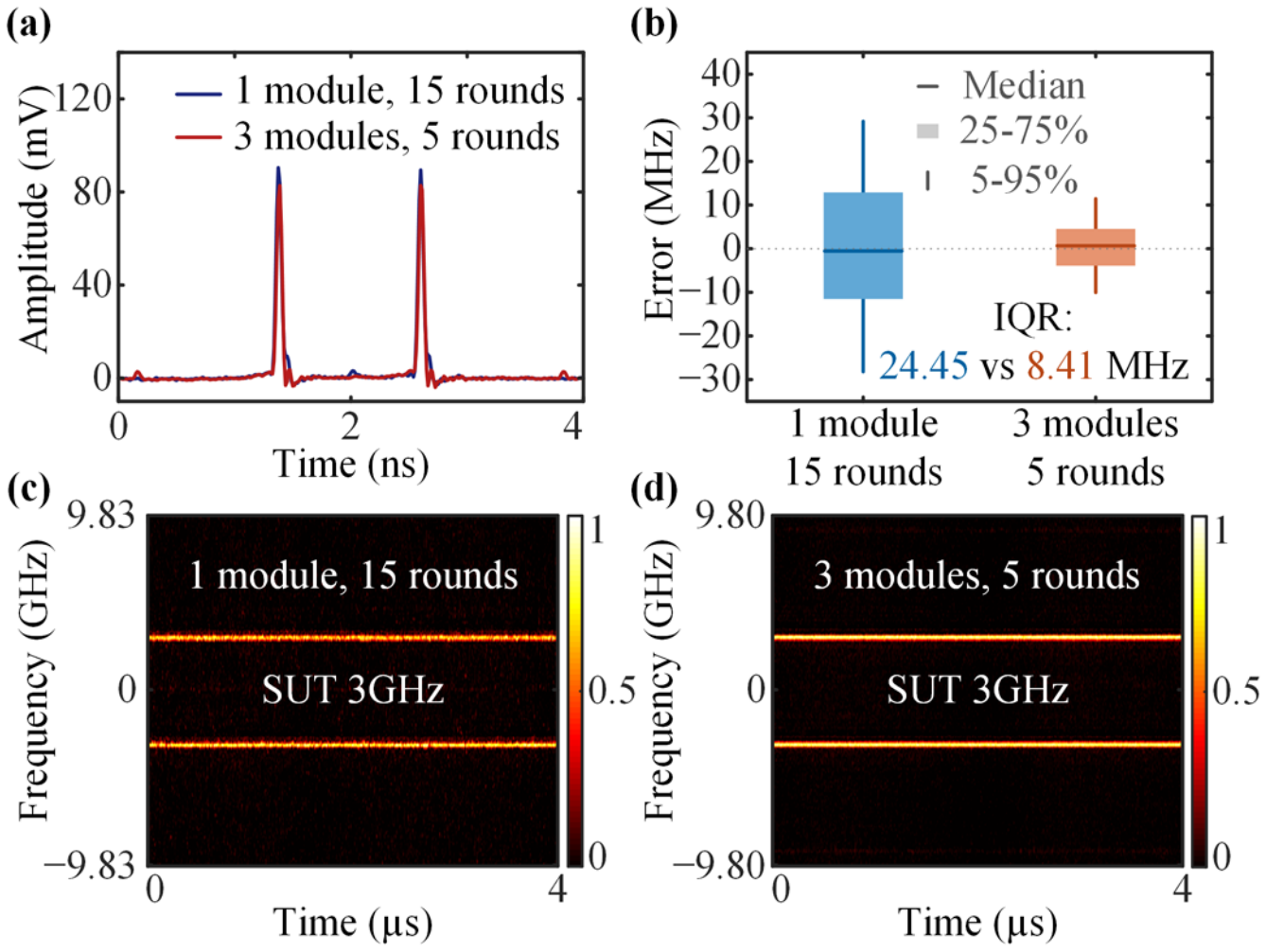

Fig. 9. (a) Compressed pulses and (b) frequency measurement error statistics for a 3-GHz single-tone SUT, comparing two configurations with an equivalent accumulated dispersion, i.e., one DCF module extracted at $N = 15$ and three DCF modules extracted at $N = 5$. (c), (d) Time–frequency analysis results for the same 3-GHz single-tone SUT over 4 μs for the two configurations, respectively.

Figure 9(a) shows that the two configurations produce nearly identical compressed pulses, with pulsewidths of 52.99 and 52.50 ps, corresponding to frequency resolutions of 260.42 and 257.28 MHz, respectively. The difference between the two resolutions is approximately 1.2%. Figure 9(b) compares the measurement error for a 3-GHz single-tone SUT. The median frequency errors are −0.51 and +0.68 MHz, and the IQRs are 24.45 and 8.41 MHz for the one-module and three-module configurations, respectively. Additionally, the mean frequency errors for the one-module and three-module configurations are +0.26 and +0.51 MHz, respectively, with standard deviations of 18.76 and 6.44 MHz. The comparable median errors and mean errors indicate that both calibrated mappings provide accurate frequency retrieval, whereas the larger IQR and standard deviation at $N = 15$ is consistent with greater ASE accumulation expected from the additional round trips. Figures 9(c) and 9(d) show the time–frequency analysis results over 4 μs for the two configurations, each obtained by stacking 1000 successive chirp periods and corresponding to a temporal resolution of 4 ns. In both configurations, a pair of mirror frequency components appears at approximately ±3 GHz and persists without interruption over the entire observation window, indicating that the SUT frequency is retrieved in every chirp period with no injection gap. The trace positions remain stable across all 1000 periods, consistent with the error statistics in Fig. 9(b). A closer comparison further reveals that the background noise in Fig. 9(c) is visibly higher and the traces are less pronounced than those in Fig. 9(d), which reflects the lower signal-to-noise ratio caused by the stronger ASE accumulation over the 15 round trips. These results confirm that both configurations maintain the same FTTM required for signal-frequency retrieval, despite the different ways in which the GDD is accumulated.

Taken together, these results demonstrate that the required compression condition and FTTM can be reproduced using different combinations of DCF module count and target round-trip number. However, the different error statistics in Fig. 9(b) indicate that this flexibility does not guarantee identical measurement accuracy and repeatability. The comparison therefore reveals a trade-off between reducing the required DCF module count and controlling round-trip-dependent noise. Increasing $N$ allows fewer DCF modules to be used, but the additional round trips increase ASE accumulation and reduce the signal-to-noise ratio, which can degrade measurement accuracy.

### *4.2 Comparison with other microwave frequency measurement schemes*

Table 1 compares the proposed RFSL-based system with representative FTTM-based microwave frequency measurement schemes in terms of the analysis bandwidth, the frequency resolution, the temporal resolution, the dispersion requirement, the OSC bandwidth, and the measurement continuity. A clear pattern emerges from this comparison: each existing scheme attains its reported performance only at the expense of at least one of these metrics, and none of them simultaneously provides tens-of-megahertz frequency resolution, nanosecond-scale temporal resolution, tens-of-gigahertz analysis bandwidth, and continuous measurement.

In frequency-sweeping and filtering schemes, the frequency resolution is governed by the bandwidth of the frequency-selective filter under the matching condition with the chirp rate. The pulsewidths of the mapped pulses are typically on the nanosecond or sub-nanosecond scale, so that they can be captured by low-bandwidth oscilloscopes: the short-time Fourier transform (STFT) based on stimulated Brillouin scattering (SBS) in [21], for example, achieves a 60-MHz frequency resolution with only a 3-GHz oscilloscope. However, tens-of-megahertz frequency resolution requires a filter bandwidth of the same order, which under the matching condition restricts the chirp rate to the GHz/μs or even GHz/ms level. Over a broad analysis bandwidth, the temporal resolution of these schemes is therefore limited to the microsecond or even millisecond scale.

In dispersion-based schemes, nanosecond-scale temporal resolution are readily available, since the temporal resolution is simply the period of the chirp signal. The frequency resolution, however, is set by the total dispersion: at a given analysis bandwidth, finer frequency resolution requires proportionally larger dispersion. With only a single dispersive element, the available dispersion is limited, and the frequency resolution therefore remains at the gigahertz level [29, 31, 32]; moreover, the broad analysis bandwidths reported in these schemes come with picosecond-scale compressed pulses, whose capture demands proportionally fast oscilloscopes, reaching 500 GHz in [29]. Since the frequency resolution improves with the accumulated dispersion, fiber loops have been introduced to accumulate the dispersion over multiple round trips, lifting the resolution to the megahertz level; existing loop implementations, however, each relinquish a different metric: the passive loop in [33] gives up the analysis bandwidth, which is restricted to 0.53 GHz by the free spectral range of the loop, whereas the switch-gated DDA in [34] gives up continuity, since a new signal slice can be injected only after the previous slice has been extracted and the loop cleared.

By contrast, the proposed RFSL-based DDA retains the resolution enhancement of dispersion accumulation without sacrificing continuity, since the signals at the target round-trip numbers are selected in the frequency domain rather than by temporal gating. It therefore combines tens-of-megahertz frequency resolution, nanosecond-scale temporal resolution, a ~20-GHz analysis bandwidth, and continuous measurement, and its frequency resolution can be reconfigured by redesigning the electrical chirp and retuning the optical filter, without modifying the optical hardware structure. Its main costs are the optical bandwidth occupied by the circulating signal, which scales with the round-trip number and reaches about 1.26 THz at $N = 31$, and the ASE accumulation over the round trips, which limits the usable round-trip number and therefore prevents the finest frequency resolution from reaching the 27.9-MHz value of the switch-gated DDA scheme, and an analysis bandwidth limited to half the frequency shift (20.25 GHz here) to avoid spectral overlap, with the calibrated analysis bandwidth at $N = 31$ being 19.44 GHz. In principle, this bandwidth can be extended by jointly increasing the chirp bandwidth and the frequency shift to preserve spectral separation between adjacent round trips. In addition, reducing loop loss and suppressing ASE accumulation would support more round trips and thereby increase the accumulated GDD. The 37.03-GHz analysis bandwidth of the switch-gated DDA is larger, but its chirp sweeps only 18.52 GHz, within one half of each 64-ns period: the duty-cycle-enabling technique doubles the ambiguity-free bandwidth by operating at a 1/2 duty cycle, leaving the SUT unmeasured during the idle half of every period. The larger bandwidth and longer period of the switch-gated DDA thus come at the cost of continuity, whereas the proposed RFSL-based DDA provides an analysis bandwidth of 19.44 GHz and maintains a 100% duty cycle with no portion of the SUT discarded. Overall, none of the schemes in Table 1 cover this metric combination. By advancing dispersion-accumulation-based measurement from intermittent to continuous operation, the RFSL can capture short-duration and nonstationary signals in dynamic and congested spectra that would otherwise fall into the blind intervals of switched schemes, a capability directly relevant to dynamic spectrum access, radar–communication interference monitoring, and electronic reconnaissance.

**Table 1. Comparison of Different FTTM-Based Photonics-Assisted Microwave Measurement Systems**

| Ref. | Method | Key technique | Analysis bandwidth | Frequency resolution | Temporal resolution | GDD @ wavelength | OSC bandwidth | Measurement continuity |
|---|---|---|---|---|---|---|---|---|
| [21] | Frequency-sweeping and filtering | SBS effect | 12 GHz | 60 MHz | 2 μs | No need | 3 GHz | Continuous |
| [29] | Dispersion | Parabolic phase modulation | 448 GHz | 16 GHz | 62.5 ps | 26 $ps^2$ @ 1550 nm | 500 GHz | Continuous |
| [31] | | Talbot array illumination | 92 GHz | 2.2 GHz | 1.5 ns | 2600 $ps^2$ @ 1550 nm | 28 GHz | Continuous |
| [32] | | V-shaped chirped signal and duty-cycle enabling | 63.2 GHz | 1.1 GHz | 13.75 ns | 8657 $ps^2$ @ 1546.6 nm | 20 GHz | Continuous; intermittent (with duty-cycle enabling) |
| [33] | | Periodic comb filter[a] | 0.53 GHz | 30 MHz | 30 ns | 566,570 $ps^2$ @ 1540 nm | 20 GHz | Continuous |
| [34] | | Switch-gated DDA[b] | 37.03 GHz | 27.9 MHz | 64 ns (duty cycle of 1/2) | 275,076 $ps^2$ @ 1549.64 nm | 20 GHz | Intermittent |
| **This work** | | **RFSL-based DDA**[c] | **19.44 GHz**[d] | **45.4 MHz** | **25 ns** | **204,643 $ps^2$ @ 1551.4 nm**[e] | **20 GHz** | **Continuous** |

[a] The analysis bandwidth is restricted by the free spectral range of the passive fiber loop.

[b] The reported analysis bandwidth and temporal resolution benefited from a 1/2 injection duty cycle, under which half of the signal under test was discarded, and the measurement is intermittent because each signal slice must be extracted and the loop cleared before the next injection

[c] The only scheme in this table that simultaneously provides a tens-of-megahertz frequency resolution, a tens-of-nanosecond temporal resolution, a tens-of-gigahertz analysis bandwidth, and continuous measurement.

[d] The analysis bandwidth is limited by the spectral-separation condition $f_{\mathrm{s}} > 2B_{\mathrm{chirp}}$ and can be extended by jointly increasing the chirp bandwidth and the frequency shift to preserve spectral separation between adjacent round trips.

[e] Accumulated over 31 round trips. Owing to the 40.5-GHz frequency shift per round trip, the optical carrier sweeps from 1551.4 nm to approximately 1561.6 nm, and the value is the sum of the wavelength-dependent contributions of the individual round trips according to Eq. (6). The usable round-trip number is limited by ASE-induced degradation of the optical signal-to-noise ratio; reducing loop loss and suppressing ASE accumulation would support more round trips and thereby increase the accumulated GDD.

## 5. Conclusion

In summary, we have proposed and experimentally demonstrated a dispersion-accumulation-based continuous microwave frequency measurement method using an RFSL. By incorporating an FS inside the loop, different round trips are tagged at different optical frequencies, so that the signal at the target round-trip number is selected in the frequency domain rather than the time domain, which eliminates the injection gating and loop clearing required in switch-gated schemes and achieves a 100% optical-injection duty cycle. A wavelength-dependent dispersion accumulation model is established to estimate the matched chirp rate for each target round-trip number. These theoretical estimates guide the chirp-parameter design, while system calibration corrects the residual FTTM mismatch for accurate frequency retrieval. To the best of our knowledge, this is the first report of a dispersion-based microwave photonic frequency measurement system that, while possessing the capability of ultra-large dispersion accumulation, achieves both continuous measurement of the SUT and a measurement bandwidth of several tens of GHz. In the experiment, up to 31 round trips are supported with a total accumulated dispersion of 204,643 $ps^2$, and a frequency resolution of 45.4 MHz is achieved within an analysis bandwidth of 19.44 GHz. Moreover, the measurement performance can be reconfigured simply by redesigning the electrical chirped signal and retuning the optical filter, without modifying the optical hardware: as the target round-trip number increases from 1 to 31, the frequency resolution improves from 1.16 GHz to 45.4 MHz, the temporal resolution varies accordingly from 1 ns to 25 ns, and the analysis bandwidth is maintained around 20 GHz. A power dynamic range of at least 20 dB is also demonstrated. These results indicate that the proposed method provides a continuous and reconfigurable solution for fast, high-resolution broadband microwave frequency measurement. In future work, compact implementations based on chirped fiber Bragg gratings with large group-delay dispersion and low group-delay ripple, as well as suppression of the accumulated ASE noise to support more round trips, will be explored to further enhance the practicability of the proposed system.

## Acknowledgements

National Natural Science Foundation of China (62371191, 62401207), Shanghai Oriental Talent Program (QNJY2024007), Fundamental Research Funds for the Central Universities, Science and Technology Commission of Shanghai Municipality (22DZ2229004).